\documentclass[10pt, conference, letterpaper]{IEEEtran}

\IEEEoverridecommandlockouts

\usepackage{cite}
\usepackage{amsmath,amssymb,amsfonts}
\usepackage{algorithmic}
\usepackage{algorithm}
\usepackage{graphicx}
\usepackage{textcomp}
\usepackage{xcolor}
\usepackage{colortbl}
\usepackage[colorlinks=true,linkcolor=blue,citecolor=blue]{hyperref}
\usepackage{booktabs}
\usepackage{multirow}
\usepackage{url}
\usepackage{balance}
\usepackage{stfloats}
\usepackage{xspace}
\definecolor{bestbase}{HTML}{D62728}
\definecolor{secondbase}{HTML}{F28E2B}
\colorlet{bestcell}{bestbase!28!white}
\colorlet{secondcell}{secondbase!22!white}
\definecolor{unseenap}{HTML}{FFF2CC}

\newcommand{\unseenaplabel}[1]{\colorbox{unseenap}{\strut #1}}

\newcommand{\ours}{\textnormal{\texttt{WiScout}}\xspace}
\def\BibTeX{{\rm B\kern-.05em{\sc i\kern-.025em b}\kern-.08em
    T\kern-.1667em\lower.7ex\hbox{E}\kern-.125emX}}

\begin{document}

\title{\ours: A Radio-Visual Digital Twin for On-Site WiFi Deployment Planning}

\author{\IEEEauthorblockN{Haifeng Jia\textsuperscript{1,*}, Xingyuan Ding\textsuperscript{1,*}, Ruxin Wang\textsuperscript{1}, Minyang Qu\textsuperscript{1}, Yibo Pi\textsuperscript{1,2,\S}, and Cailian Chen\textsuperscript{2,3}}
\IEEEauthorblockA{\textsuperscript{1}Global College, Shanghai Jiao Tong University, Shanghai, China\\
\textsuperscript{2}School of Automation and Intelligent Sensing, Shanghai Jiao Tong University, Shanghai, China\\
\textsuperscript{3}Key Laboratory of System Control and Information Processing, Ministry of Education of China, Shanghai, China}
\thanks{\textsuperscript{*}Haifeng Jia and Xingyuan Ding contributed equally to this work.}
\thanks{\textsuperscript{\S}The corresponding author is Yibo Pi (yibo.pi@sjtu.edu.cn).}}

\maketitle

\begin{abstract}
    WiFi deployment planning traditionally requires technicians to evaluate candidate access point (AP) placements using prior layout information. Recent wireless digital twins enable site-specific propagation modeling and deployment optimization, but often depend on specialized sensing hardware or involve lengthy computation.
    We present \ours, an on-site radio-visual digital twinning system built around the monocular camera, inertial measurement unit, and commodity WiFi interface of a base-model smartphone. During a guided walkthrough, \ours progressively reconstructs a metric-scale dense visual twin and plans successive trajectory segments according to visual and radio informativeness. Using the recovered geometry, it learns a relightable and AP-differentiable radio twin that faithfully predicts received signal strength indicator (RSSI) values under unseen AP placements without retraining and enables efficient gradient-based deployment optimization.
    We evaluate \ours through software-in-the-loop execution in three real-world indoor scenes. It achieves mean trajectory and Chamfer distance errors of 0.19~m and 0.24~m, respectively, and outperforms state-of-the-art baselines on unseen-AP RSSI prediction in every scene, with a median error of 3.99~dB across scenes. In the Doorway scenario, the complete workflow produces a deployment plan that achieves nearly 100\% coverage in about 12~min.
\end{abstract}



\section{Introduction}
\label{sec:intro}

WiFi has become the primary connectivity infrastructure for homes, enterprises, and public venues, making reliable deployment planning increasingly important. Reliable WiFi service depends not only on protocol design, but also on where access points (APs) are installed and how they are configured. Deployment planning has traditionally relied on pre-obtained 2D floorplans and commercial RF planning tools~\cite{netally2024airmagnet}. Recent advances instead reconstruct the propagation environment directly from wireless measurements, giving rise to site-specific wireless digital twins~\cite{zhao2023nerf2,amballa2026can,lai2026non,lai2026surface}. Such radio twins enable accurate radio propagation prediction throughout an environment and provide a significantly more informative basis for WiFi deployment planning.

Despite its promise, wireless digital twinning remains constrained by its reliance on a single sensing modality.
Visual input naturally complements wireless measurements by providing explicit 3D environment information that wireless observations alone can recover only at limited fidelity. It also enables rich scene understanding, including material segmentation and identification~\cite{kamari2023mmsv}, producing a substantially more faithful representation of the physical environment. Recent advances therefore combine wireless measurements with visual scene reconstruction to construct higher-fidelity digital twins through multi-modal scene understanding~\cite{matson2024online,lan2026building,chen2026physically,ying2026horama,chen2024rfcanvas}. Compared with wireless-only digital twins, this multi-modal representation substantially improves environmental fidelity and enables more accurate estimation of site-specific signal distributions.
This evolution extends wireless digital twinning from a single sensing modality to multi-modal digital twinning.

While multi-modal digital twinning substantially improves environmental fidelity, its practical use for on-site deployment planning remains challenging. In practice, technicians typically carry only a base-model mobile device equipped with a minimal sensing suite, including a monocular camera, an inertial measurement unit (IMU), and a WiFi interface, without specialized sensing hardware. At the same time, radio-visual twinning and deployment planning must be completed within the limited time budget of a routine site visit.
Together, these device and time constraints expose a fundamental gap between existing multi-modal twinning systems and the practical requirements of on-site deployment planning.

To bridge this gap, we begin with dense visual twinning. Given the sensing capabilities available on base-model mobile devices, visual-inertial simultaneous localization and mapping (SLAM) is a natural option~\cite{zhu2026vigs,wu2025vings,campos2021orb}. However, existing visual-inertial SLAM systems are primarily designed either for robust localization through sparse feature landmarks \cite{campos2021orb} or for high-quality novel view synthesis through dedicated scene representations \cite{zhu2026vigs,wu2025vings}.
Although effective for their respective goals, neither representation is designed for downstream radio twinning, which instead relies on dense geometric structures for twinning techniques such as ray tracing. 
Dense monocular SLAM~\cite{murai2025mast3r,zhang2025monst3r,shen2026grs} therefore provides a more suitable foundation by explicitly reconstructing dense scene geometry.

Meanwhile, scalability becomes another practical challenge in large environments. Maintaining a single global dense SLAM incurs substantial memory overhead, while passive and unguided scanning becomes increasingly inefficient as the scene scales up. These two factors motivate a progressive planning framework that interleaves dense monocular SLAM with trajectory planning. Also, IMU-assisted scale alignment is required to recover a consistent metric scale. The resulting metric reconstruction both gives the recovered geometry physical meaning for radio propagation and enables independently reconstructed segments to be seamlessly integrated along the guided walkthrough.


Based upon the recovered dense visual twin, the next challenge is to build a planning-ready radio twin. Existing radiance-field and Gaussian-splatting methods often bake transmitter configurations into the reconstructed scene representation~\cite{zhao2023nerf2,wang2026city,yang2026gsrf,wen2025wrf}, making the learned twin specific to the measured deployment and unable to generalize to unseen AP placements. We therefore introduce a \emph{relightable} radio twin, which can faithfully predict radio propagation under unseen AP placements and configurations without reconstructing or retraining the scene. To achieve this, we model fixed scene geometry, spatially varying materials, and AP configurations, then estimate the material parameters and AP transmit powers from real-world WiFi measurements through inverse rendering. This explicit decomposition prevents transmitter-specific effects from being absorbed into the scene representation, enabling the same reconstructed environment to support unseen AP placements and configurations.

Relightability alone, however, is insufficient for deployment planning. Existing optimization methods either rely on gradient-detached search, such as simulated annealing~\cite{ma2024automs}, or require lengthy policy training before deployment optimization, as in deep reinforcement learning~\cite{lee2025autobs}. We therefore further require the radio twin to be fully differentiable with respect to AP parameters. By adopting a surface-centric volumetric rendering pipeline, gradients can be propagated directly to AP configurations, enabling efficient gradient-based optimization instead of black-box search.
Although RFDT~\cite{chen2026physically} already enables AP-differentiable radio twinning, its explicit material representation relies on material segmentation typically obtained using Vision-Language Models (VLMs)~\cite{an2026taming,ying2026horama}. This visual inference can mis-segment ambiguous surfaces and cannot reliably recover RF-critical material properties such as surface roughness. Moreover, RFDT considers only specular reflection and edge diffraction, limiting its ability to capture diffuse propagation in narrow indoor environments.

\begin{figure*}[t]
    \centering
    \includegraphics[page=1,width=0.86\linewidth]{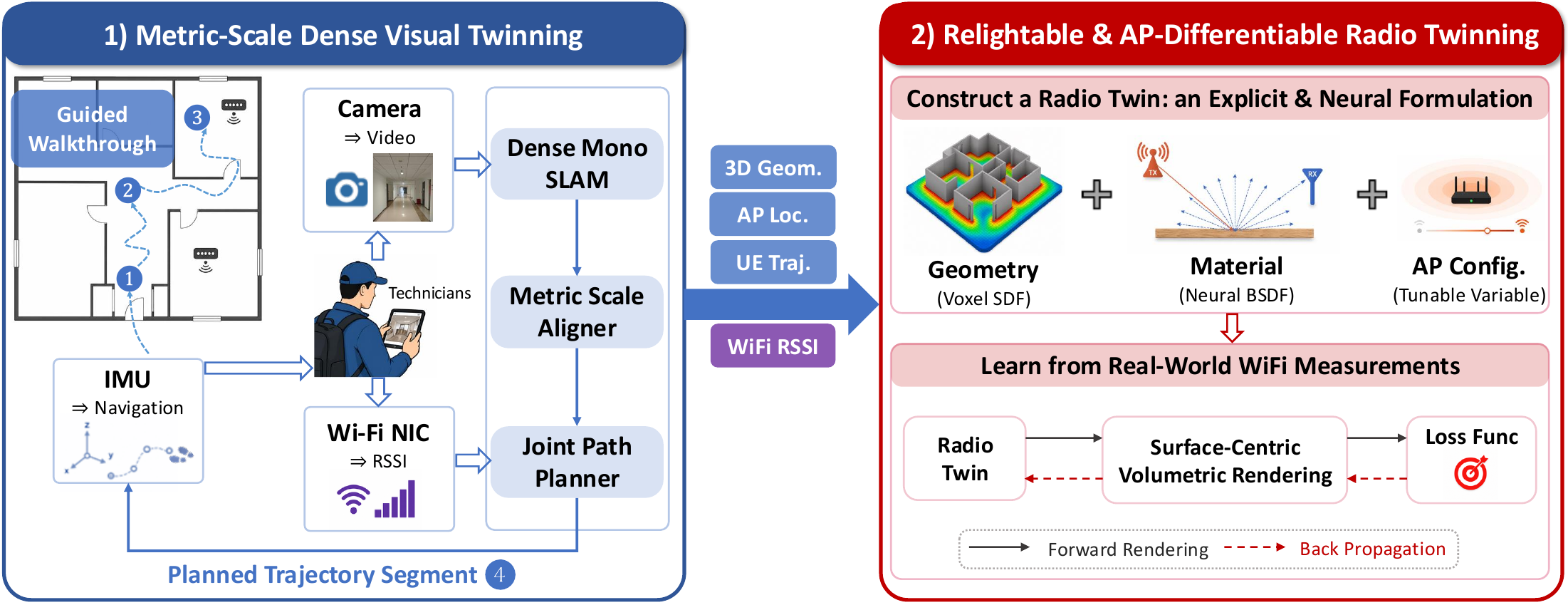}
    \caption{\textbf{Overview of the radio-visual digital twinning system in \ours}.
    \textbf{(1) Metric-scale dense visual twinning.}
    During a guided smartphone walkthrough, dense monocular SLAM and metric-scale alignment progressively update the visual twin, while a joint path planner selects each new trajectory segment based on the evolving visual twin to improve the efficiency of both visual exploration and radio data collection.
    \textbf{(2) Relightable and AP-differentiable radio twinning.}
    Building upon the recovered visual geometry, \ours formulates the radio twin using fixed voxel-SDF geometry, a neural BSDF material model, and differentiable AP configurations. It then learns the radio twin from real-world WiFi measurements using surface-centric volumetric inverse rendering.}
    \label{fig:framework-overview}
\end{figure*}

To this end, we present \ours, a radio-visual digital twinning system for on-site WiFi deployment planning, as illustrated in Fig.~\ref{fig:framework-overview}. Specifically, \ours progressively alternates between dense monocular SLAM and trajectory planning during a single walkthrough. At each stage, the technician follows the trajectory segment recommended by \ours, with IMU readings providing short-range motion guidance during execution. The newly collected monocular video and WiFi measurements are then incorporated to update the current twin and plan the next segment. \ours adopts dense monocular SLAM~\cite{murai2025mast3r} for scene reconstruction, recovers metric scale by aligning the reconstructed camera trajectory with the planned metric trajectory using the Umeyama algorithm, and selects subsequent exploration frontiers using visual observability ranking with radio awareness. Once the dense visual twin is reconstructed, its geometry is treated as sufficiently accurate and remains fixed throughout radio twinning. Upon this fixed geometry, the radio twin represents scene geometry with a signed distance function (SDF), spatially varying materials with a bidirectional scattering distribution function (BSDF), and AP configurations as differentiable variables. The material parameters and AP transmit powers are then estimated from real-world WiFi measurements through a surface-centric volumetric renderer, yielding a relightable and AP-differentiable radio twin that supports efficient gradient-based deployment planning rather than black-box search.

We implement \ours through software-in-the-loop execution and evaluate it across three real-world indoor scenes of increasing scale. Across these scenes, \ours achieves mean trajectory and Chamfer distance errors of 0.19~m and 0.24~m, respectively, and consistently obtains the lowest unseen-AP RSSI prediction error, with a median mean absolute error (MAE) of 3.99~dB across scenes. In the Doorway case study, the complete workflow produces a deployment plan with nearly 100\% coverage in about 12~min, including only 4~min for deployment planning compared with 32 and 76~min for the two baselines. Together, these results demonstrate that an accurate, relightable, and differentiable radio-visual twin can support on-site WiFi deployment planning within the time budget of a routine site visit.

The key contributions of this paper are as follows.
\begin{itemize}
    \item We present \ours, a radio-visual digital twinning framework for on-site WiFi deployment planning. It constructs a metric-scale dense visual twin through a closed-loop guided walkthrough that plans trajectory segments according to visual and radio informativeness, thereby establishing its 3D geometric foundation.
    \item We develop a relightable and AP-differentiable radio twin that represents fixed scene geometry with a voxel SDF, spatially varying materials with a neural BSDF that captures both specular reflection and diffuse scattering, and AP configurations as differentiable variables. It enables faithful RSSI prediction for unseen AP placements and direct gradient-based deployment optimization.
    \item We implement the complete \ours workflow in a software-in-the-loop execution platform and evaluate it across three real-world indoor scenes. The results demonstrate accurate metric-scale dense visual twinning and relightable RSSI prediction, together with efficient deployment planning within a tight on-site time budget.
\end{itemize}

\section{System Design}
\label{sec:design}

\subsection{Overview}

As illustrated in Fig.~\ref{fig:framework-overview}, \ours is a radio-visual digital twinning system for on-site WiFi deployment planning. During a guided smartphone walkthrough, \ours progressively reconstructs a metric-scale dense visual twin while jointly planning the next trajectory segment for efficient visual exploration and radio data collection (\S\ref{sec:trajectory}). Building upon the recovered visual geometry, it learns a relightable and AP-differentiable radio twin through explicit-neural scene formulation and measurement-driven inverse rendering (\S\ref{sec:emulator}). This radio twin enables reliable RSSI prediction under unseen AP configurations. We then use the resulting twin for efficient gradient-based WiFi deployment planning (\S\ref{sec:optimizer}).

\subsection{Metric-Scale Dense Visual Twinning}
\label{sec:trajectory}

During an on-site walkthrough, \ours progressively reconstructs a metric-scale visual twin while collecting WiFi measurements for downstream radio twinning. Since the scene geometry is unknown before reconstruction, trajectory planning cannot be performed beforehand. \ours therefore alternates between visual reconstruction, trajectory planning, and metric-scale alignment in a closed loop, thereby integrating the aligned reconstruction outputs from each segment into a cumulative one. At each iteration, the cumulative visual twin guides the next trajectory segment while jointly considering dense visual SLAM and radio data collection. The following paragraphs describe how the visual twin is progressively reconstructed and used to guide the subsequent walkthrough.

\noindent\textbf{Dense monocular SLAM.}
We use MASt3R-SLAM~\cite{murai2025mast3r}, which takes the incoming monocular video as input and incrementally reconstructs a dense visual twin while estimating the user equipment (UE) trajectory $\{\mathbf{p}_t\}_{t=1}^{T}$, without requiring camera intrinsics~\cite{murai2025mast3r}. The resulting dense reconstruction is a colored point cloud stored in a \texttt{.ply} file. However, acquiring this point cloud through an unguided walkthrough becomes inefficient as the scene scale grows, motivating joint path planning over the evolving reconstruction. Moreover, each reconstructed segment remains in an arbitrary-scale coordinate frame, motivating metric-scale alignment before it can be integrated into the cumulative visual twin.

\begin{figure*}[!t]
    \centering
    \begin{minipage}[t]{0.30\textwidth}
        \vspace{0pt}
        \centering
        \includegraphics[width=\linewidth]{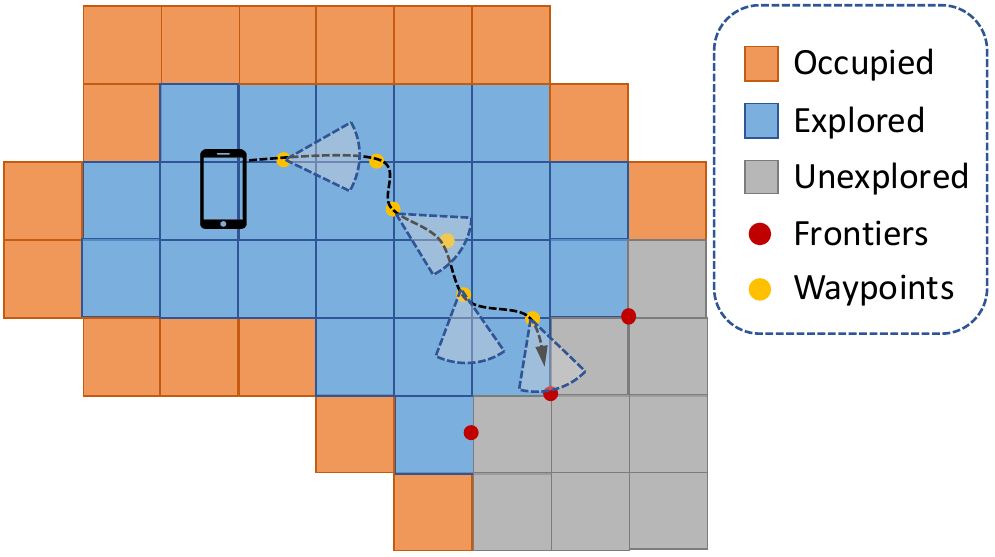}
        \caption{Frontier-Based Exploration.}
        \label{fig:frontier-based-exploration}
    \end{minipage}
    \hfill
    \begin{minipage}[t]{0.68\textwidth}
        \vspace{-2pt}
        \centering
        \includegraphics[width=\linewidth]{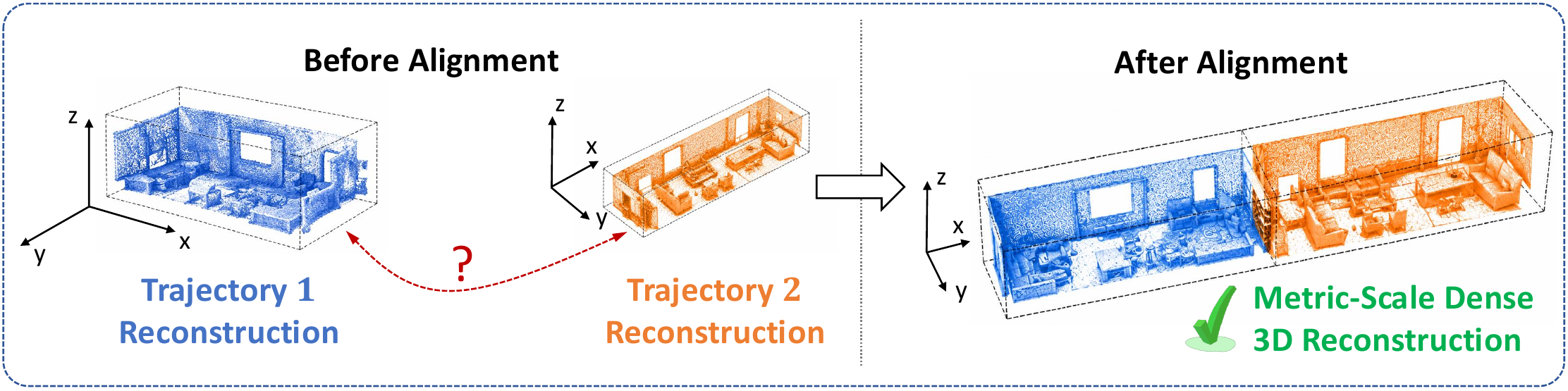}
        \caption{Metric Scale Alignment via the Umeyama Algorithm.}
        \label{fig:metric-scale-alignment}
    \end{minipage}
\end{figure*}

\noindent\textbf{Joint path planning.}
Before any scene geometry is available, \ours follows a predefined metric initialization path to bootstrap the first visual twin and provide a reference for metric-scale alignment. After initialization, the cumulative SLAM occupancy grid $\mathcal{M}$ becomes the geometric input to the planner. \ours extracts a candidate set $\mathcal{C}$ from frontier clusters between reconstructed free space and unknown space, as illustrated in Fig.~\ref{fig:frontier-based-exploration}. For each candidate $c\in\mathcal{C}$, it uses the A* graph-search algorithm to compute a collision-free path $P_c$ on $\mathcal{M}$ and evaluates three complementary planning scores.

The visual observability score evaluates each candidate path according to its expected benefit for visual reconstruction. It favors paths that observe landmarks from diverse directions. Let $\mathbf{p}\in\mathbb{R}^{2}$ be the horizontal projection of a candidate pose and let $\mathcal{V}(\mathbf{p})$ contain the horizontal projections of aligned SLAM landmarks visible from that pose within the camera field of view and sensing range. We compute the visual observation matrix at pose $\mathbf{p}$ as
\begin{equation}
    \mathbf{O}_{\mathrm{vis}}(\mathbf{p})
    =\sum_{\mathbf{l}_i\in\mathcal{V}(\mathbf{p})}
    \frac{\mathbf{l}_i-\mathbf{p}}
    {\|\mathbf{l}_i-\mathbf{p}\|_2}
    \frac{(\mathbf{l}_i-\mathbf{p})^{\mathsf T}}
    {\|\mathbf{l}_i-\mathbf{p}\|_2}
    \in\mathbb{R}^{2\times2}.
    \label{eq:trajectory-visual-observation}
\end{equation}
We plan in the horizontal plane because the walkthrough follows a floor-level occupancy grid and the smartphone camera captures sufficient vertical context in ordinary indoor scenes. Environments that require substantial vertical motion or contain multi-level geometry are outside the scope of the current planner. Let $\mathcal{P}_2(P)$ contain the poses on $P$ with at least two visible landmarks. We use the minimum eigenvalue of $\mathbf{O}_{\mathrm{vis}}(\mathbf{p})$ to measure the weakest localization direction,
\begin{equation}
    U_{\mathrm{vis}}(P)
    =\frac{1}{|\mathcal{P}_2(P)|}
    \sum_{\mathbf{p}\in\mathcal{P}_2(P)}
    \lambda_{\min}\!\left(\mathbf{O}_{\mathrm{vis}}(\mathbf{p})\right).
    \label{eq:trajectory-visual-score}
\end{equation}
A large $U_{\mathrm{vis}}$ indicates that the visible landmarks constrain motion in multiple directions rather than forming a nearly rank-one configuration.

The AP uncertainty score quantifies the spatial information that a candidate path provides for AP localization, which favors the paths that constrain the largest amount of unresolved space using spatially informative RSSI measurements. Let $\mathcal{X}$ be the discretized free-space domain and let $u_b(\mathbf{x})\in[0,1]$ denote the remaining observation uncertainty for basic service set identifier (BSSID) $b$ at location $\mathbf{x}$. It is initialized to one and decays around visited measurement locations. The expected reduction produced by candidate path $P$ is
\begin{equation}
    \begin{aligned}
    U_{\mathrm{ap}}(P)
    &=\sum_{b\in\mathcal{B}}\sum_{\mathbf{x}\in\mathcal{X}}
    u_b(\mathbf{x})\\
    &\quad\times\Bigg[1-
    \prod_{\mathbf{p}\in P}\Bigg(1-
    \exp\!\left(
    -\frac{\|\mathbf{x}-\mathbf{p}\|_2^2}{2\ell_b^2}
    \right)\Bigg)\Bigg],
    \end{aligned}
    \label{eq:trajectory-ap-score}
\end{equation}
where $\ell_b$ is the spatial correlation length estimated from visited RSSI measurements.

The material observability score quantifies how completely a candidate path observes reconstructed surfaces across positions and viewing angles. It encourages both spatial coverage and viewing-angle diversity over these surfaces. Let $\Omega$ denote the discretized domain of surface-normal directions. For each $\theta\in\Omega$, $G_\theta$ contains the wall cells associated with direction $\theta$, while $C_\theta$ records the cells already observed and $H_\theta$ records the occupied viewing-angle bins. Candidate-path ray casting predicts the newly covered cells $\Delta C_\theta(P)$ and newly occupied bins $\Delta B_\theta(P)$ for different scanning directions. We weight each gain by the remaining spatial and angular coverage,
\begin{equation}
    \begin{aligned}
        U_{\mathrm{mat}}(P)
        =\sum_{\theta\in\Omega}\Bigg[
        &\overbrace{
        \left(1-\frac{|C_\theta|}{|G_\theta|}\right)
        \frac{|\Delta C_\theta(P)|}{|G_\theta|}}
        ^{\text{\scriptsize Spatial Coverage Gap}}\\
        +&\underbrace{
        \left(1-\frac{\|H_\theta\|_0}{n_b}\right)
        \frac{|\Delta B_\theta(P)|}{n_b}}
        _{\text{\scriptsize Viewing-Angle Coverage Gap}}
        \Bigg],
    \end{aligned}
    \label{eq:trajectory-material-score}
\end{equation}
where $n_b$ is the number of viewing-angle bins. This weighting naturally shifts exploration away from surface directions that are already well covered.

The final selection combines frontier size with the three planning scores. Since each candidate $c$ is a frontier cluster, its cardinality $|c|$ is the number of grid cells in that cluster and approximates the amount of unexplored space exposed by it,
\begin{equation}
    \begin{aligned}
        c_{\mathrm{best}}
        =\arg\max_{c\in\mathcal{C}}\ \Big\{
        &|c|\big(1+w_{\mathrm{vis}}U_{\mathrm{vis}}(P_c)\\
        &\quad+w_{\mathrm{ap}}U_{\mathrm{ap}}(P_c)
        +w_{\mathrm{mat}}U_{\mathrm{mat}}(P_c)\big)
        \Big\}.
    \end{aligned}
    \label{eq:trajectory-joint-objective}
\end{equation}
We use $w_{\mathrm{vis}}=0.1$, $w_{\mathrm{ap}}=1.0$, and $w_{\mathrm{mat}}=0.5$ in all subsequent evaluations.
After selecting $c_{\mathrm{best}}$, \ours simplifies its A* path and adds an alternating zigzag motion near the frontier. The zigzag introduces lateral visual parallax and observes reconstructed materials from additional directions, while every generated waypoint remains collision checked against $\mathcal{M}$. The resulting turn and translation waypoints form the next executable trajectory segment.

\noindent\textbf{Metric-scale alignment.}
For each executed segment, dense monocular SLAM provides a scale-ambiguous camera trajectory $\{\mathbf{p}_t\}_{t=1}^{T}$. The guidance module records the corresponding metric reference trajectory $\{\mathbf{q}_t\}_{t=1}^{T}$ as the technician completes the instructed turn and translation steps. The system assumes that each instructed step is completed before the next step begins, while allowing bounded execution error as evaluated in \S\ref{sec:eval-slam}. We pair the two point sets by timestamp. Given these paired trajectories, the aligner outputs a scale $s$, rotation $\mathbf{R}$, and translation $\mathbf{t}$ that map the SLAM coordinate system into the metric coordinate system. \ours obtains this similarity transform using the Umeyama algorithm~\cite{gong2024umeyama},
\begin{equation}
    (s^*,\mathbf{R}^*,\mathbf{t}^*)=\arg\min_{s,\mathbf{R},\mathbf{t}}
    \sum_{t=1}^{T}\left\|\mathbf{q}_t-
    \left(s\mathbf{R}\mathbf{p}_t+\mathbf{t}\right)\right\|_2^2.
    \label{eq:umeyama}
\end{equation}
The closed-form solution first centers the paired trajectories as $\tilde{\mathbf{p}}_t=\mathbf{p}_t-\bar{\mathbf{p}}$ and $\tilde{\mathbf{q}}_t=\mathbf{q}_t-\bar{\mathbf{q}}$, then stacks them row-wise into $\mathbf{P}_0$ and $\mathbf{Q}_0$. A singular value decomposition (SVD) of their cross-covariance directly recovers the rotation,
\begin{equation}
    \mathbf{C}=\mathbf{P}_0^{\mathsf T}\mathbf{Q}_0
    =\mathbf{U}\boldsymbol{\Sigma}\mathbf{V}^{\mathsf T}
    \quad\Longrightarrow\quad
    \mathbf{R}^*=\mathbf{V}\mathbf{U}^{\mathsf T}.
    \label{eq:umeyama-rotation}
\end{equation}
The singular values determine the scale, and the two centroids then determine the translation,
\begin{equation}
    s^*=\frac{\sum_i\sigma_i}
    {\sum_{t=1}^{T}\|\tilde{\mathbf{p}}_t\|_2^2},
    \qquad
    \mathbf{t}^*=\bar{\mathbf{q}}
    -s^*\mathbf{R}^*\bar{\mathbf{p}}.
    \label{eq:umeyama-scale-translation}
\end{equation}
If $\det(\mathbf{R}^*)<0$, we flip the final row of $\mathbf{V}^{\mathsf T}$, recompute $\mathbf{R}^*$, and replace $\sum_i\sigma_i$ in Eq.~\eqref{eq:umeyama-scale-translation} with $\sum_{i=1}^{d-1}\sigma_i-\sigma_d$, where $d$ is the trajectory dimension. The resulting transform is applied to both the SLAM trajectory and the reconstructed geometry. As illustrated in Fig.~\ref{fig:metric-scale-alignment}, the aligned segment is then registered into the cumulative metric visual twin.

\subsection{Relightable and AP-Differentiable Radio Twinning}
\label{sec:emulator}

Building upon the recovered metric visual twin, we first define the radio twin representation, followed by surface-centric volumetric renderer design and measurement-driven reconstruction via differentiable inverse rendering.

\noindent\textbf{Radio twin representation.}
The radio twin is represented by three complementary components that describe scene geometry, surface scattering, and transmitters. Its geometry is inherited from the metric visual twin. We fit a grid-based voxel signed distance function (SDF) $\Phi_{\mathrm{sdf}}$ to the reconstructed colored point cloud and store its values on a uniform grid $\mathcal{G}$. The scene surface $\mathcal{S}$ is the zero level set of this SDF,
\begin{equation}
    \Phi_{\mathrm{sdf}}:\mathbb{R}^{3}\rightarrow\mathbb{R},
    \qquad
    \mathcal{S}=\left\{
    \mathbf{x}\in\mathbb{R}^{3}\mid\Phi_{\mathrm{sdf}}(\mathbf{x})=0
    \right\}.
    \label{eq:radio-surface}
\end{equation}
At each surface intersection point $\mathbf{p}_{\mathrm{x}}$, we evaluate the SDF gradient using centered finite differences and normalize it to obtain the outward surface normal,
\begin{equation}
    \hat{\mathbf{n}}_{\mathrm{px}}
    =\frac{\nabla_{\mathbf{x}}\Phi_{\mathrm{sdf}}(\mathbf{p}_{\mathrm{x}})}
    {\left\|\nabla_{\mathbf{x}}\Phi_{\mathrm{sdf}}(\mathbf{p}_{\mathrm{x}})\right\|_2}
    \label{eq:radio-surface-normal}
\end{equation}
where $\mathbf{p}_{\mathrm{x}}\in\mathcal{S}$.
Surface interactions are represented by a neural bidirectional scattering distribution function (BSDF), whose mapping is
\begin{equation}
    \left(\mathbf{p}_{\mathrm{x}},\hat{\boldsymbol{\omega}}_l,
    \hat{\boldsymbol{\omega}}_v,\hat{\mathbf{n}}_{\mathrm{px}}\right)
    \overset{\Theta_{\mathrm{bsdf}}}{\longmapsto}
    f_{\mathrm{s}}\in\mathbb{R}_{>0}.
    \label{eq:radio-bsdf}
\end{equation}
Given an intersection point $\mathbf{p}_{\mathrm{x}}$, unit incident direction $\hat{\boldsymbol{\omega}}_l$, unit outgoing direction $\hat{\boldsymbol{\omega}}_v$, and unit surface normal $\hat{\mathbf{n}}_{\mathrm{px}}$, the BSDF produces a positive scattering gain.
Finally, each AP $k$ is represented by $\mathbf{a}^{(k)}=(\mathbf{x}_k^{\mathrm{ap}},P_{\mathrm{tx}}^{(k)})$. Its position and transmit power are treated as tunable variables within the deep learning framework. Together, these components explicitly decompose the propagation environment and transmitter configuration.

\begin{figure}[!t]
    \centering
    \includegraphics[width=0.86\columnwidth]{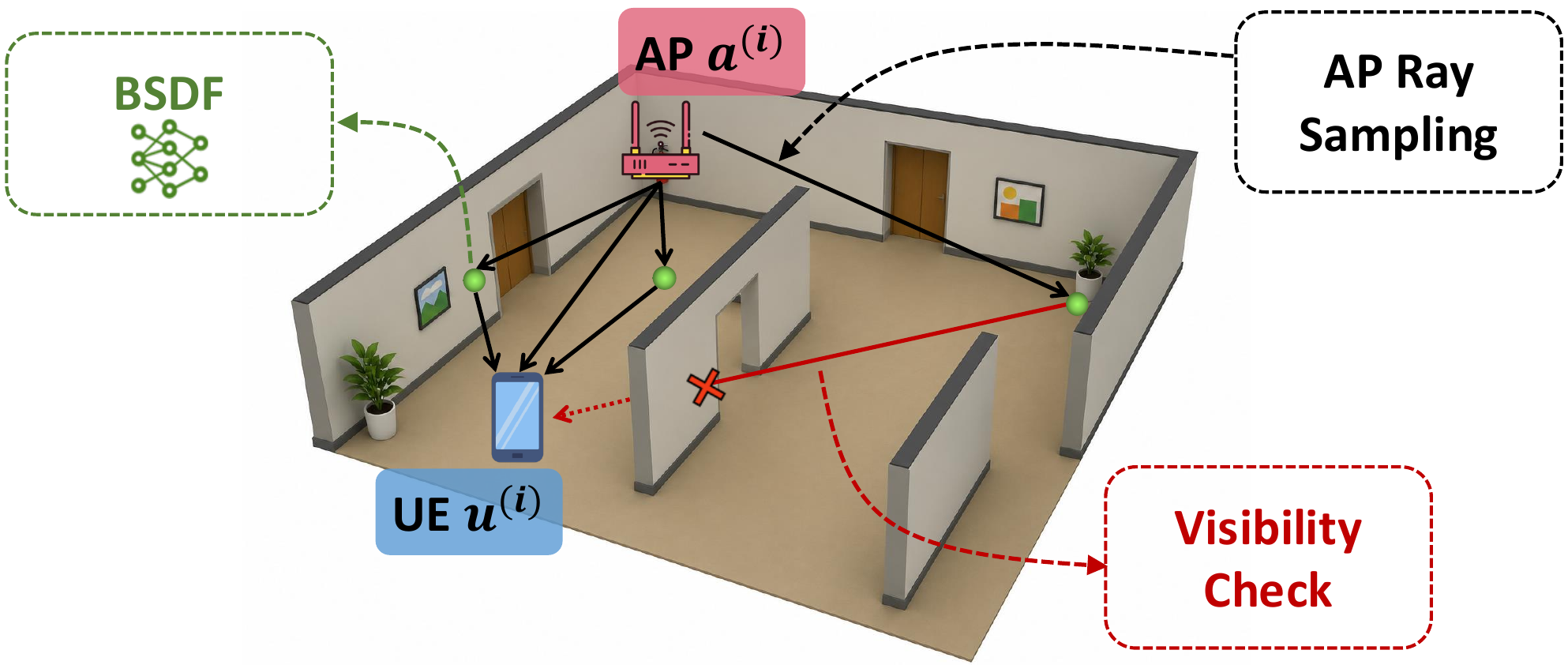}
    \caption{Surface-Centric Volumetric Rendering.}
    \label{fig:surface-centric-rendering}
\end{figure}

\noindent\textbf{Surface-centric volumetric rendering.}
As shown in Fig.~\ref{fig:surface-centric-rendering}, given an AP configuration $\mathbf{a}$ and a UE position $\mathbf{u}$, the renderer $\mathcal{R}_{\Theta_{\mathrm{bsdf}}}(\mathbf{a},\mathbf{u})$ estimates line-of-sight visibility and candidate single-bounce scattering points over the fixed voxel SDF. Along each ray, sampled SDF values are converted into soft occupancy densities, from which standard volume-rendering transmittance and weights are computed. The resulting soft visibility of a segment from $\mathbf{x}_a$ to $\mathbf{x}_b$ is
\begin{equation}
    \mathbb{I}_{\mathrm{vis}}^{a\rightarrow b}=1-\sum_i w_i.
    \label{eq:soft-visibility}
\end{equation}

We uniformly sample rays originating from the AP. For each sampled ray $\ell$, a differentiable first-crossing test identifies the first free-space-to-surface transition. Let $h_i$ denote the corresponding first-crossing weights. The soft hit indicator and scattering point are
\begin{equation}
    \mathbb{I}_{\mathrm{hit}}^{(\ell)}=\sum_i h_i,
    \qquad
    \mathbf{p}_{\mathrm{x}}^{(\ell)}=
    \frac{\sum_i h_i\bar{\mathbf{x}}_i}
    {\mathbb{I}_{\mathrm{hit}}^{(\ell)}+\epsilon},
    \label{eq:soft-hit}
\end{equation}
where $\bar{\mathbf{x}}_i$ is the interpolated zero-crossing point and $\epsilon>0$ prevents division by zero for rays without a surface crossing. This formulation preserves explicit surface interactions while keeping visibility and intersection estimation differentiable with respect to the ray endpoints.

The renderer then accumulates the direct path and $L$ single-bounce paths in the amplitude domain. For bounce path $\ell$, let $L_{\mathrm{fs}}^{(\ell)}=L_{\mathrm{fs}}^{\mathrm{ap}\rightarrow\mathrm{px},(\ell)}L_{\mathrm{fs}}^{\mathrm{px}\rightarrow\mathrm{ue},(\ell)}$. We abbreviate the corresponding BSDF output as $f_{\mathrm{s}}^{(\ell)}$. The received power is
\begin{equation}
    \begin{aligned}
        P_{\mathrm{rx}}
        &=P_{\mathrm{tx}}\cdot\Big(
        \mathbb{I}_{\mathrm{vis}}^{\mathrm{ap}\rightarrow\mathrm{ue}}
        \cdot L_{\mathrm{fs}}^{\mathrm{ap}\rightarrow\mathrm{ue}}\\
        &\quad+\sum_{\ell=1}^{L}
        \mathbb{I}_{\mathrm{hit}}^{(\ell)}
        \cdot\mathbb{I}_{\mathrm{vis}}^{\mathrm{ap}\rightarrow\mathrm{px},(\ell)}
        \cdot\mathbb{I}_{\mathrm{vis}}^{\mathrm{px}\rightarrow\mathrm{ue},(\ell)}
        \cdot L_{\mathrm{fs}}^{(\ell)}\cdot f_{\mathrm{s}}^{(\ell)}\Big)^2.
    \end{aligned}
    \label{eq:radio-rendering}
\end{equation}
This formulation keeps surface interactions explicit while using volumetric weights only to obtain soft scattering points and visibility.

\noindent\textbf{Measurement-driven twin training via inverse rendering.}
Let $\mathcal{D}=\{(\mathbf{a}^{(i)},\mathbf{u}^{(i)},P_{\mathrm{rx}}^{\mathrm{gt},(i)})\}_{i=1}^{N}$ contain the AP configuration, receiver position, and measured RSSI for each sample.
\ours estimates the material parameters and AP transmit powers by minimizing an L1 loss
\begin{equation}
    \mathcal{L}_{\mathrm{twin}}=
    \frac{1}{N}\sum_{i=1}^{N}\left|
    \mathcal{R}_{\Theta_{\mathrm{bsdf}}}
    \left(\mathbf{a}^{(i)},\mathbf{u}^{(i)}\right)
    -P_{\mathrm{rx}}^{\mathrm{gt},(i)}\right|,
    \label{eq:twin-fitting}
\end{equation}
where both $\mathcal{R}_{\Theta_{\mathrm{bsdf}}}$ and $P_{\mathrm{rx}}^{\mathrm{gt},(i)}$ denote received power in dBm, with the latter corresponding to the measured RSSI. The loss is thus evaluated directly in the dB domain. This prevents high-power samples from dominating the optimization and treats equal RSSI deviations consistently across signal levels.
Gradients from the RSSI error pass through the renderer to update $\Theta_{\mathrm{bsdf}}$ and the AP transmit powers while preserving the visual geometry and AP positions.


\subsection{WiFi Deployment Planning}
\label{sec:optimizer}

The fitted twin predicts how AP placement and configuration affect coverage and interference.
AP positions can be optimized directly, but commodity APs expose discrete channel center frequencies and integer-valued transmit-power levels.
\ours relaxes both discrete variables during optimization and restores supported configurations afterward.
Together with the AP-differentiable radio twin, this relaxation completes the gradient path from the deployment score to AP positions, channels, and transmit powers, enabling efficient on-site planning.

\noindent\textbf{Differentiable deployment representation.}
Let $\mathcal{F}=\{f_1<\cdots<f_M\}$ be the supported channel center frequencies, let $z_j$ be the continuous channel variable for AP $j$, and define each transition midpoint as $b_m=(f_m+f_{m+1})/2$.
We replace hard quantization with a differentiable staircase
\begin{equation}
    \tilde f_j(z_j,\tau)=f_1+\sum_{m=1}^{M-1}(f_{m+1}-f_m)
    \operatorname{sigmoid}\left(\frac{z_j-b_m}{\tau}\right).
    \label{eq:soft-deployment}
\end{equation}
The temperature $\tau$ controls the sharpness of the steps. As $\tau$ decreases, $\tilde f_j$ approaches the nearest supported channel center frequency while retaining gradients during optimization.
We apply the same staircase relaxation to integer-valued transmit power. Also, AP position, channel, and transmit-power variables are updated sequentially while the other variable blocks remain fixed. During position updates, each AP is constrained to the free-space candidate region. The final channel and power values are projected to their nearest supported configurations.

\noindent\textbf{Planning objective and optimization.}
For receiver locations $\mathcal{U}$, the radio twin predicts the RSSI $r_{u,j}$ from every AP $j\in\mathcal{A}$ at each receiver $u$. The serving AP is $j^\star(u)=\arg\max_{j\in\mathcal{A}}r_{u,j}$ and the serving RSSI is $r_u=r_{u,j^\star(u)}$.
The coverage score is
\begin{equation}
    \mathcal{G}_{\mathrm{cov}}=\frac{1}{|\mathcal{U}|}
    \sum_{u\in\mathcal{U}}\operatorname{sigmoid}
    \left(r_u-\mathrm{thr}_{\mathrm{cov}}\right),
    \label{eq:coverage-gain}
\end{equation}
where $\mathrm{thr}_{\mathrm{cov}}$ is the target RSSI threshold, and a larger $\mathcal{G}_{\mathrm{cov}}$ indicates better coverage.
To account for channel overlap and received interference strength jointly, let $g_{u,j}=10^{r_{u,j}/10}$ denote the received power in the linear domain. Let $S_j(f)$ denote the normalized power spectral shape of AP $j$ around zero frequency. The overlap between APs $j$ and $k$ is
\begin{equation}
    \rho_{j,k}=
    \int_{-\infty}^{+\infty}
    S_j(f-\tilde f_j)S_k(f-\tilde f_k)\,df.
    \label{eq:spectral-overlap}
\end{equation}
The interference penalty is the received interference power weighted by this spectral overlap and normalized by the serving power,
\begin{equation}
    \begin{aligned}
        \mathcal{P}_{\mathrm{int}}
        &=\frac{1}{|\mathcal{U}|}\sum_{u\in\mathcal{U}}
        \frac{
        \sum_{k\in\mathcal{A}\setminus\{j^\star(u)\}}
        g_{u,k}\rho_{j^\star(u),k}}
        {g_{u,j^\star(u)}+\epsilon},
    \end{aligned}
    \label{eq:interference-penalty}
\end{equation}
where $\epsilon$ prevents numerical instability. Despite WiFi's collision avoidance and backoff, we optimize worst-case concurrent AP transmissions without relying on latency-inducing contention. The objective is piecewise differentiable, with gradients passing through the current serving and interfering branches. A subsequent forward pass updates these roles when the strongest AP changes.
The complete deployment score is
\begin{equation}
    \mathcal{S}_{\mathrm{plan}}=
    \mathcal{G}_{\mathrm{cov}}-
    \lambda_{\mathrm{int}}\mathcal{P}_{\mathrm{int}},
    \label{eq:planning-score}
\end{equation}
where $\lambda_{\mathrm{int}}$ is the interference penalty weight. The score is upper bounded by 1, with a larger value indicating a better deployment. We minimize the complementary loss $\mathcal{L}_{\mathrm{plan}}=1-\mathcal{S}_{\mathrm{plan}}$.
Combined with the proposed AP-differentiable radio twin, this loss is piecewise differentiable with respect to the AP deployment variables, allowing gradient-based optimization algorithms to be readily applied.

\section{Implementation}
\label{sec:implementation}

\noindent\textbf{Implementation configurations.}
We represent geometry as a fixed voxel SDF with 0.25~m cells. The BSDF uses 6-band positional encoding and Rusinkiewicz half-angle encoding~\cite{rusinkiewicz1998new}. During visual twinning, the planner guides the technician to locate each AP, whose recorded position remains fixed during radio-twin training for ray-cache reuse. We sample AP rays every $5^\circ$ across $360^\circ$ azimuth and $180^\circ$ elevation and train with Adam for 10,000 iterations on an NVIDIA RTX 3090 in approximately 3--6~min. Deployment planning uses $\mathrm{thr}_{\mathrm{cov}}=-50$~dBm and $\lambda_{\mathrm{int}}=0.1$.


\noindent\textbf{Software-in-the-loop execution.}
\ours targets a practical workflow in which a phone streams camera, IMU, and WiFi data to an edge or cloud server for reconstruction, radio-twin training, and planning. We assume that the technician follows each IMU-guided trajectory with limited execution error and evaluate its impact in \S\ref{sec:eval-slam}.
To isolate human variation, our software-in-the-loop execution reproduces this workflow under controlled conditions. At each planned pose, the execution engine uses PyTorch3D~\cite{ravi2020accelerating} and LiDAR-scanned geometry to render the monocular view that the technician's phone would capture, then replays measured RSSI at the visited location. Feeding these path-conditioned observations back to \ours preserves the planning and sensing loop under repeatable conditions.

\section{Evaluation}
\label{sec:eval}

\begin{figure}[!t]
    \centering
    \includegraphics[width=\columnwidth]{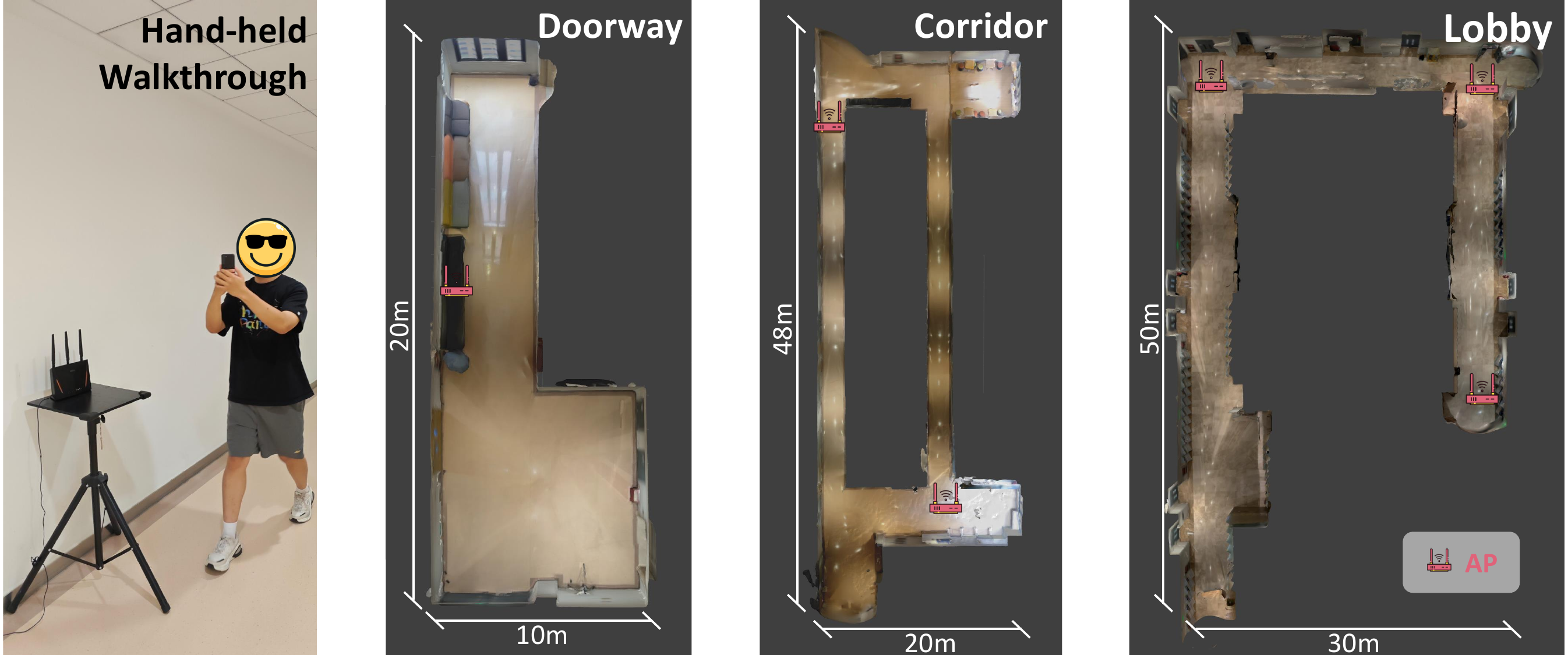}
    \vspace{-10pt}
    \caption{Real-World Evaluation Scenes.}
    \label{fig:evaluation-scenes}
\end{figure}

\subsection{Experimental Setup}
\label{sec:eval-setup}

\begin{figure*}[!t]
    \begin{minipage}[t]{0.16\textwidth}
        \vspace{0pt}
        \centering
        \includegraphics[width=\linewidth]{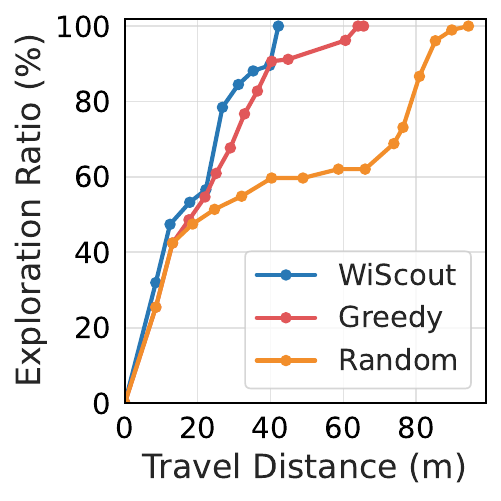}
        \vspace{-20pt}
        \caption{Exploration Efficiency (Doorway, \emph{Small}).}
        \label{fig:exploration-vs-waypoints}
    \end{minipage}
    \hfill
    \begin{minipage}[t]{0.16\textwidth}
        \vspace{0pt}
        \centering
        \includegraphics[width=\linewidth]{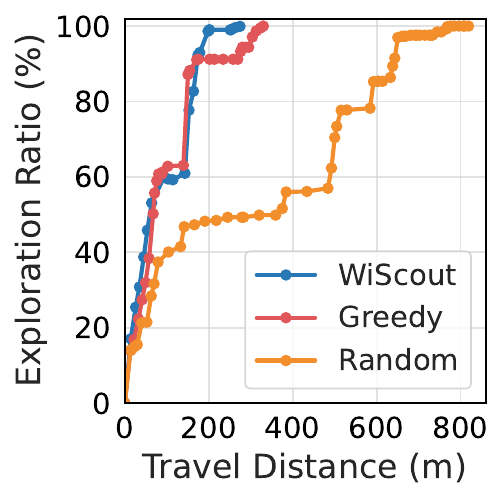}
        \vspace{-20pt}
        \caption{Exploration Efficiency (Corridor, \emph{Mid}).}
        \label{fig:exploration-vs-waypoints-corridor}
    \end{minipage}
    \hfill
    \begin{minipage}[t]{0.16\textwidth}
        \vspace{0pt}
        \centering
        \includegraphics[width=\linewidth]{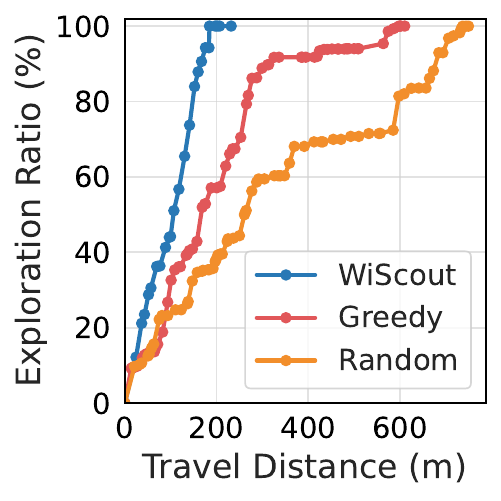}
        \vspace{-20pt}
        \caption{Exploration Efficiency (Lobby, \emph{Large}).}
        \label{fig:exploration-vs-waypoints-lobby}
    \end{minipage}
    \hfill
    \begin{minipage}[t]{0.24\textwidth}
        \vspace{0pt}
        \centering
        \includegraphics[height=0.68\linewidth]{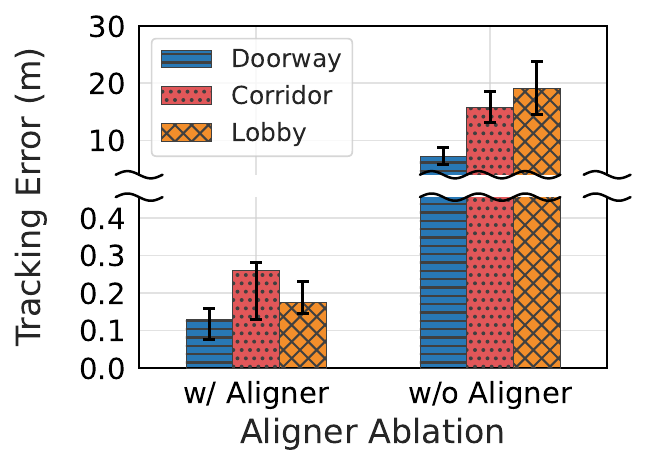}
        \vspace{-10pt}
        \caption{Absolute Trajectory Error with and without our metric aligner.}
        \label{fig:aligner-ate}
    \end{minipage}
    \hfill
    \begin{minipage}[t]{0.24\textwidth}
        \vspace{0pt}
        \centering
        \includegraphics[height=0.68\linewidth]{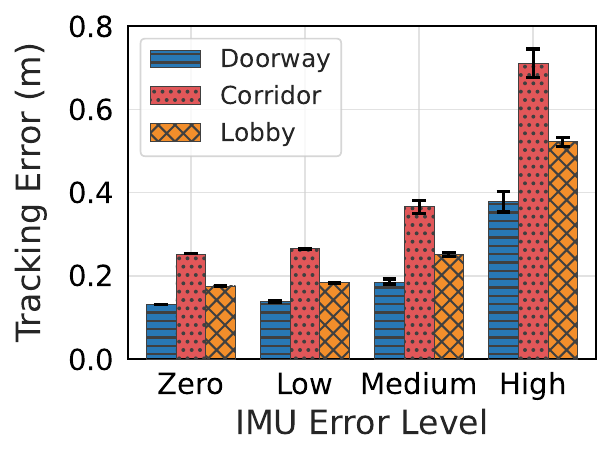}
        \vspace{-10pt}
        \caption{Absolute Trajectory Error under Increasing IMU Perturbation.}
        \label{fig:imu-perturbation-ate}
    \end{minipage}
\end{figure*}

\noindent\textbf{Evaluation scenes.}
As shown in Fig.~\ref{fig:evaluation-scenes}, we evaluate \ours across three real-world indoor scenes with increasing scale. \emph{(i) Doorway} is a small $10\,\mathrm{m}\times 20\,\mathrm{m}$ indoor transition area connecting two halls and is primarily used for controlled experiments and closed-loop workflow validation. \emph{(ii) Corridor} is a medium-sized $20\,\mathrm{m}\times 48\,\mathrm{m}$ ring-shaped hallway that stresses loop closure and the spatial consistency of visual twinning. \emph{(iii) Lobby} is a large $30\,\mathrm{m}\times 50\,\mathrm{m}$ open indoor space that stresses system scalability.
We place one, two, and three APs in the three scenes, respectively, and use the resulting measurements to learn each radio twin. After twin construction, we optimize the AP configurations while keeping the number of APs unchanged.

\noindent\textbf{Hardware platforms.}
The execution interface follows the sensing capabilities of a base-model Samsung Galaxy S21 smartphone equipped with a monocular RGB camera, an IMU, and a commodity WiFi interface. Reference scene geometry is collected using the LiDAR scanner on an iPhone 17 Pro Max. We use ASUS RT-AC86U access points operating in the 5~GHz band under standard WiFi channel configurations.

\subsection{Visual Twinning Performance}
\label{sec:eval-slam}

\begin{table}[!t]
    \caption{Overall
    Visual Twinning Performance across Scenes.}
    \label{tab:geometry-reconstruction}
    \centering
    \footnotesize
    \setlength{\tabcolsep}{3pt}
    \begin{tabular}{@{}lcccc@{}}
        \toprule
        \multirow{2}{*}{\textbf{Scene}}
        & \multicolumn{1}{c}{\textbf{Tracking}}
        & \multicolumn{3}{c}{\textbf{3D Dense Mapping}} \\
        \cmidrule(lr){2-2}
        \cmidrule(lr){3-5}
        & \textbf{ATE (m)$^\downarrow$}
        & \textbf{Accuracy (m)$^\downarrow$}
        & \textbf{Completion (m)$^\downarrow$}
        & \textbf{Chamfer (m)$^\downarrow$} \\
        \midrule
        Doorway  & 0.130 & 0.208 & 0.124 & 0.166 \\
        Corridor & 0.260 & 0.226 & 0.121 & 0.174 \\
        Lobby    & 0.176 & 0.371 & 0.366 & 0.368 \\
        \bottomrule
    \end{tabular}
\end{table}

\noindent\textbf{Dense visual twinning and tracking performance.}
Table~\ref{tab:geometry-reconstruction} summarizes the trajectory estimation and geometry reconstruction performance of \ours across the three evaluation scenes. We report the absolute trajectory error (ATE) for trajectory estimation, together with pointwise accuracy, completion, and their average Chamfer distance for geometry reconstruction. Here, accuracy measures the average distance from each reconstructed point to its nearest reference point, and completion measures the average distance from each reference point to its nearest reconstructed point, with the Chamfer distance representing the average of these two metrics and providing an overall measure of dense geometry reconstruction quality~\cite{murai2025mast3r}. As shown in Table~\ref{tab:geometry-reconstruction}, \ours consistently achieves accurate dense visual twinning across all three scenes, maintaining low trajectory and geometry reconstruction errors despite the increasing scene scale. These results demonstrate that the proposed metric-scale visual twinning framework provides sufficiently accurate geometric reconstruction and trajectory estimation for downstream radio twinning and deployment planning using only a monocular camera and an IMU.

\noindent\textbf{Efficiency of joint path planning.}
Figs.~\ref{fig:exploration-vs-waypoints}, \ref{fig:exploration-vs-waypoints-corridor}, and \ref{fig:exploration-vs-waypoints-lobby} compare the exploration ratio achieved by different trajectory planning strategies as the walkthrough progresses. Besides the proposed visual-observability-driven planner with radio awareness, we consider two simple baselines: (i) \emph{greedy} planning, which always selects the nearest frontier, and (ii) \emph{random} planning, which randomly chooses a frontier at each iteration. As the scene scale increases, all methods require more distance to complete exploration. While greedy planning remains competitive in the Doorway and Corridor scenes due to their relatively simple layouts, its performance degrades substantially in the large Lobby scene, where locally optimal frontier selection leads to increasingly inefficient exploration. In contrast, our proposed planner consistently maintains high exploration efficiency across all three scenes, demonstrating good scalability as the scene size increases.

\noindent\textbf{Robustness of metric-scale alignment.}
Figs.~\ref{fig:aligner-ate} and \ref{fig:imu-perturbation-ate} evaluate the necessity and robustness of the proposed metric-scale aligner. As shown in Fig.~\ref{fig:aligner-ate}, without metric-scale alignment, the trajectory error exceeds 10~m across all three scenes due to accumulated scale ambiguity. The proposed aligner consistently reduces the ATE to below 0.3~m, demonstrating that accurate metric-scale alignment is essential for downstream radio twinning.
We further evaluate its robustness in Fig.~\ref{fig:imu-perturbation-ate} by perturbing the IMU-assisted walkthrough relative to the nominal trajectory generated by the path planner. Specifically, the perturbation is modeled as a random walk with translational and heading drift, resulting in approximately 0\,m, 0.15\,m, 0.50\,m, and 1.50\,m cumulative positional drift over a 10\,m walkthrough under the Zero, Low, Medium, and High settings, respectively. Although the trajectory error increases noticeably under the High setting, the proposed aligner remains robust under the Zero, Low, and Medium settings.

\subsection{Radio Twinning Accuracy and Relightability}
\label{sec:eval-radio}

\noindent\textbf{Baselines.}
We compare \ours against four representative radio twinning baselines, namely RFDT~\cite{chen2026physically}, Sionna~\cite{hoydis2022sionna}, NeRF$^2$~\cite{zhao2023nerf2}, and GSRF~\cite{yang2026gsrf}. Since RFDT and Sionna require an explicit scene model, we provide both methods with the ground-truth LiDAR reconstruction together with surface material estimation obtained from GPT-4o~\cite{openai2024hello}.
We then train them using real RSSI measurements.
Further, NeRF$^2$ and GSRF are trained following their original RSSI prediction pipelines using the collected wireless measurements. 

\begin{table*}[!t]
    \caption{Mean Absolute Error (MAE) of RSSI Prediction in dB across Three Scenes.}
    \label{tab:ring-rssi-error}
    \centering
    \footnotesize
    \setlength{\tabcolsep}{2.5pt}
    \begin{tabular}{l|cc>{\columncolor{unseenap}}c|cc>{\columncolor{unseenap}}c|cc>{\columncolor{unseenap}}c|cc>{\columncolor{unseenap}}c|cc>{\columncolor{unseenap}}c}
        \toprule
        \multirow{2}{*}{\textbf{Scene}}
        & \multicolumn{3}{c|}{\textbf{\texttt{WiScout} (Ours)}}
        & \multicolumn{3}{c|}{\textbf{RFDT}~\cite{chen2026physically}}
        & \multicolumn{3}{c|}{\textbf{Sionna}~\cite{hoydis2022sionna}}
        & \multicolumn{3}{c|}{\textbf{NeRF$^2$}~\cite{zhao2023nerf2}}
        & \multicolumn{3}{c}{\textbf{GSRF}~\cite{yang2026gsrf}} \\
        \cmidrule(lr){2-4}
        \cmidrule(lr){5-7}
        \cmidrule(lr){8-10}
        \cmidrule(lr){11-13}
        \cmidrule(lr){14-16}
        & \shortstack[c]{Seen\\UE} & \shortstack[c]{Unseen\\UE} & \shortstack[c]{Unseen\\AP}
        & \shortstack[c]{Seen\\UE} & \shortstack[c]{Unseen\\UE} & \shortstack[c]{Unseen\\AP}
        & \shortstack[c]{Seen\\UE} & \shortstack[c]{Unseen\\UE} & \shortstack[c]{Unseen\\AP}
        & \shortstack[c]{Seen\\UE} & \shortstack[c]{Unseen\\UE} & \shortstack[c]{Unseen\\AP}
        & \shortstack[c]{Seen\\UE} & \shortstack[c]{Unseen\\UE} & \shortstack[c]{Unseen\\AP} \\
        \midrule
        Doorway
        & 1.06\,dB & 2.62\,dB & \textbf{2.45\,dB}
        & 2.33\,dB & 4.92\,dB & 6.29\,dB
        & 3.18\,dB & 14.01\,dB & 7.10\,dB
        & 0.24\,dB & 3.22\,dB & 7.76\,dB
        & 0.43\,dB & 5.61\,dB & 9.32\,dB \\
        Corridor
        & 1.88\,dB & 3.53\,dB & \textbf{5.93\,dB}
        & 6.93\,dB & 6.78\,dB & 8.37\,dB
        & 9.85\,dB & 9.80\,dB & 10.78\,dB
        & 0.33\,dB & 1.45\,dB & 39.90\,dB
        & 0.85\,dB & 1.47\,dB & 29.01\,dB \\
        Lobby
        & 5.44\,dB & 7.23\,dB & \textbf{3.99\,dB}
        & 6.88\,dB & 8.23\,dB & 5.48\,dB
        & 15.46\,dB & 14.63\,dB & 6.57\,dB
        & 0.41\,dB & 1.80\,dB & 20.58\,dB
        & 1.07\,dB & 1.80\,dB & 21.74\,dB \\
        \bottomrule
    \end{tabular}\\[2pt]
    \raggedright\footnotesize\centering
    \emph{Note.} The \unseenaplabel{highlighted} columns evaluate relightable radio prediction under unseen AP placements, with the \textbf{best relightable performance bolded}.
\end{table*}

\begin{figure*}[!t]
    \begin{minipage}[t]{0.3\textwidth}
        \vspace{0pt}
        \centering
        \includegraphics[width=\linewidth]{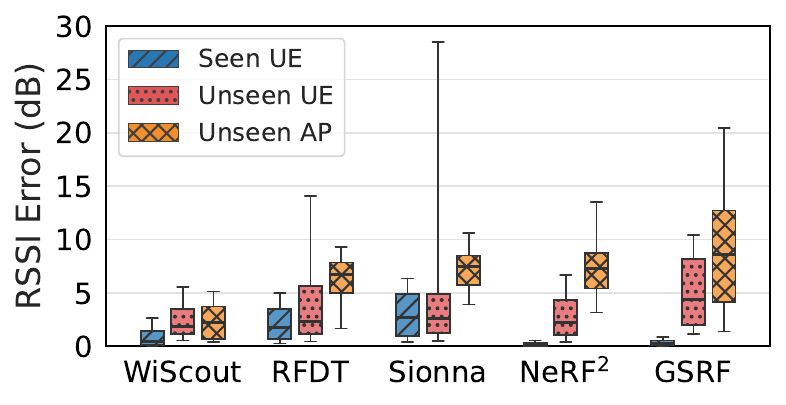}
        \vspace{-13pt}
        \caption{RSSI Error Distribution across Models.}
        \label{fig:rssi-error-boxplot}
    \end{minipage}
    \hfill
    \begin{minipage}[t]{0.34\textwidth}
        \vspace{0pt}
        \centering
        \includegraphics[width=\linewidth]{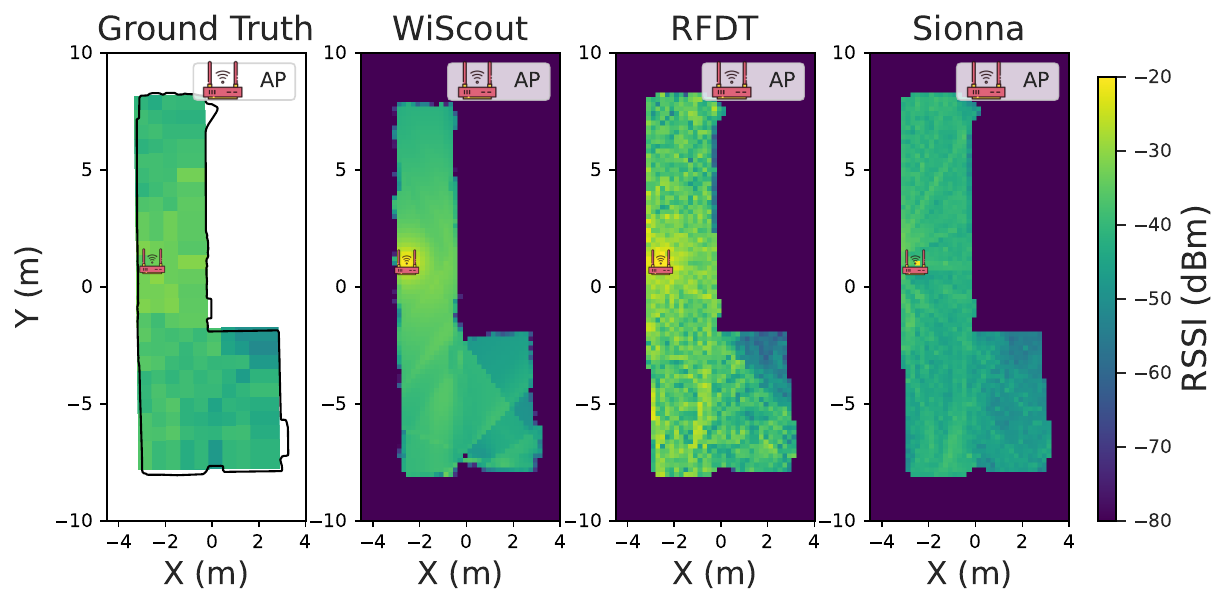}
        \vspace{-20pt}
        \caption{RSSI Prediction Performance (\emph{Seen AP}).}
        \label{fig:rssi-heatmap}
    \end{minipage}
    \hfill
    \begin{minipage}[t]{0.34\textwidth}
        \vspace{0pt}
        \centering
        \includegraphics[width=\linewidth]{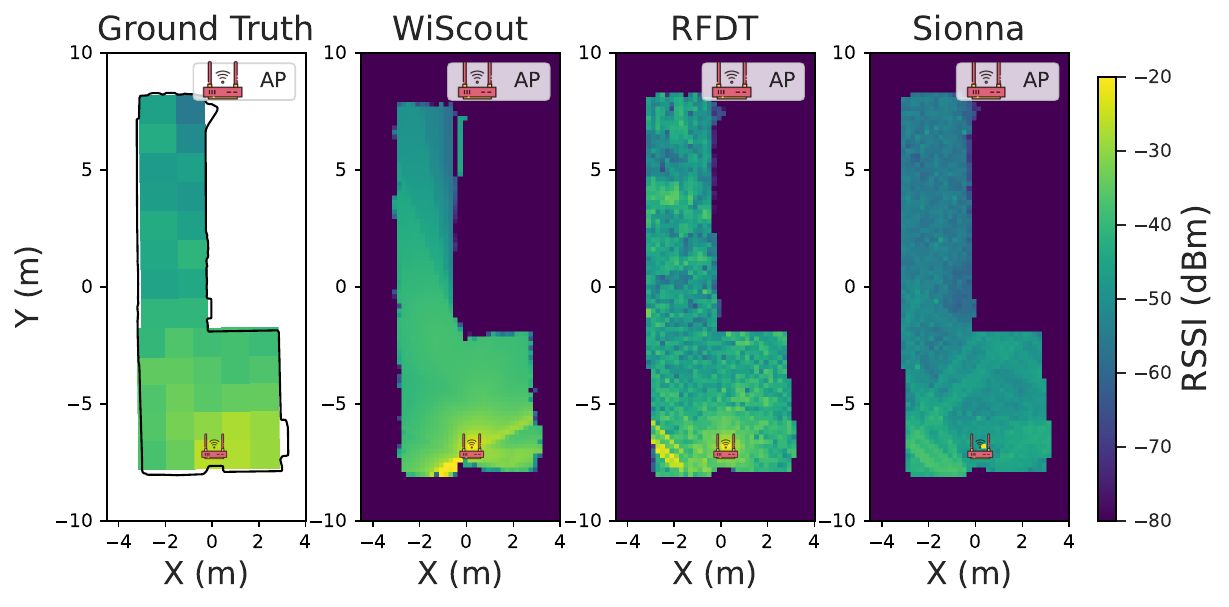}
        \vspace{-20pt}
        \caption{RSSI Prediction Performance (\emph{Unseen AP}).}
        \label{fig:relight-heatmap}
    \end{minipage}
\end{figure*}

\noindent\textbf{Datasets.} As described in \S\ref{sec:implementation}, all wireless measurements are collected from real-world site surveys. 
The measurements acquired during the guided walkthrough are used for radio twin training, while the remaining measurements are partitioned into unseen UE and unseen AP datasets to evaluate UE generalization and AP relightability, respectively. For all methods, seen UE measurements are used for training, whereas unseen UE and unseen AP are used only for evaluation.

\noindent\textbf{RSSI prediction accuracy and relightability.}
Table~\ref{tab:ring-rssi-error} compares RSSI prediction under seen UE, unseen UE, and unseen AP settings across all scenes, with Doorway results visualized in Figs.~\ref{fig:rssi-error-boxplot}, \ref{fig:rssi-heatmap}, and~\ref{fig:relight-heatmap}. The highlighted unseen-AP columns directly evaluate relightability, where \ours achieves the lowest error in every scene. NeRF$^2$ and GSRF remain competitive for seen and unseen UEs, but their error reaches 39.9\,dB for unseen APs because their scene representations entangle transmitter configurations, limiting extrapolation to new AP placements.
RFDT and Sionna instead decouple scene and transmitter representations. Despite ground-truth LiDAR geometry, both rely on external material segmentation, while RFDT models only specular reflection and edge diffraction. The missing scattering contributes to its larger error in narrow indoor spaces, as shown in Corridor~\cite{franek2011diffuse}. \ours instead learns a spatially varying BSDF from measured RSSI, capturing these scattering effects for more accurate AP relighting.

\subsection{WiFi Deployment Planning}
\label{sec:eval-deploy}

As introduced in \S\ref{sec:optimizer}, \ours formulates WiFi deployment planning as a piecewise differentiable optimization problem that enables the use of gradient-based optimization algorithms. In this evaluation, we employ the Adam optimizer~\cite{kingma2014adam} as a representative gradient-based solver. The proposed framework is readily compatible with other gradient-based optimization algorithms without modifying the planning formulation. We first introduce the baseline methods, followed by the planning results.

\noindent\textbf{Baselines \& setups.}
We compare \ours with AutoMS~\cite{ma2024automs}, a gradient-free simulated-annealing planner, and AutoBS~\cite{lee2025autobs}, a planner based on proximal policy optimization (PPO). We train the AutoBS PPO agent for 45--60 episodes until policy convergence. RFDT also supports differentiable optimization. However, it omits diffuse propagation and exhibits larger RSSI errors in Table~\ref{tab:ring-rssi-error}, so we exclude it to isolate optimizer performance from radio-twin accuracy.
All methods start from the same AP positions and configurations used to construct the learned radio twin.

\begin{figure*}[!t]
    \centering
    \begin{minipage}[t]{0.30\textwidth}
        \vspace{0pt}
        \centering
        \begin{minipage}[t]{0.73\linewidth}
            \vspace{0pt}
            \centering
            \includegraphics[width=\linewidth]{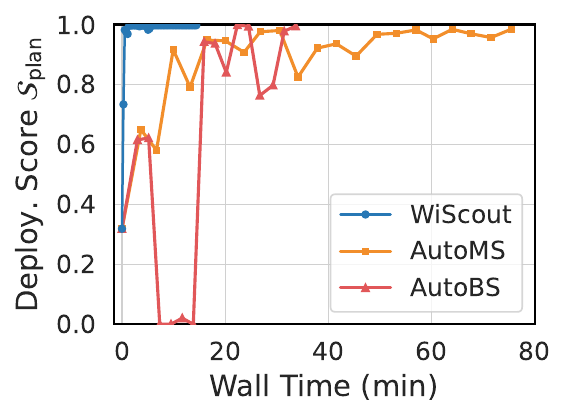}
        \end{minipage}
        \hfill
        \begin{minipage}[t]{0.20\linewidth}
            \vspace{0pt}
            \centering
            \includegraphics[width=\linewidth]{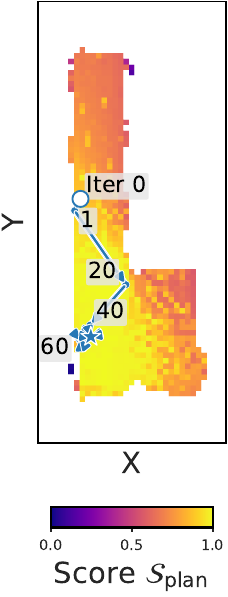}
        \end{minipage}
        \vspace{1pt}
        \caption{Deployment Score over Time and Our Traj. on Loss Landscape (Doorway, \emph{Small}).}
        \label{fig:coverage-time}
    \end{minipage}
    \hfill
    \begin{minipage}[t]{0.22\textwidth}
        \vspace{0pt}
        \centering
        \includegraphics[width=\linewidth]{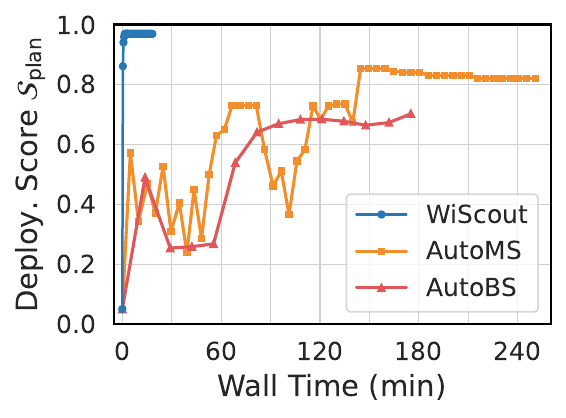}
        \vspace{-18pt}
        \caption{Deployment Score over Time (Corridor, \emph{Mid}).}
        \label{fig:coverage-time-ring}
    \end{minipage}
    \hfill
    \begin{minipage}[t]{0.22\textwidth}
        \vspace{0pt}
        \centering
        \includegraphics[width=\linewidth]{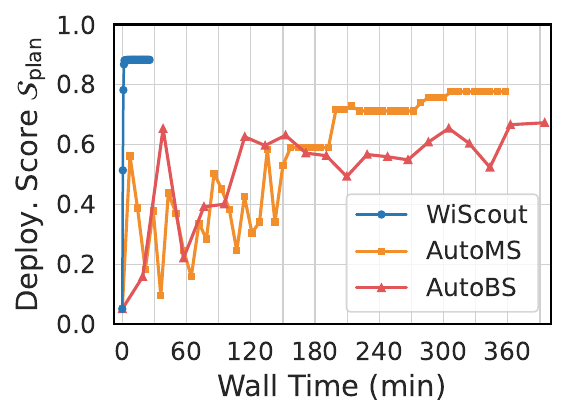}
        \vspace{-18pt}
        \caption{Deployment Score over Time (Lobby, \emph{Large}).}
        \label{fig:coverage-time-lobby}
    \end{minipage}
    \hfill
    \begin{minipage}[t]{0.22\textwidth}
        \vspace{0pt}
        \centering
        \includegraphics[width=\linewidth]{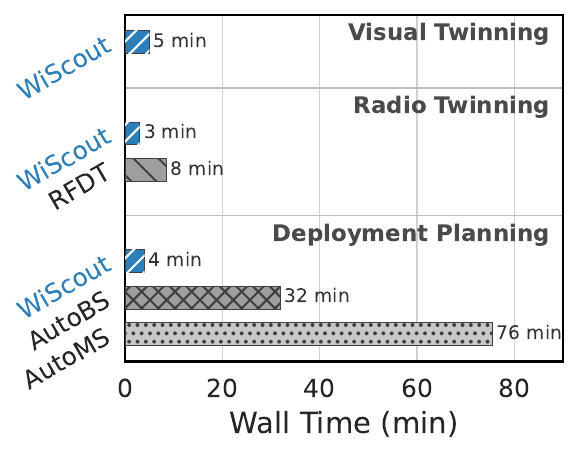}
        \vspace{-23.478pt}
        \caption{End-to-end Workflow Time (Doorway, \emph{Small}).}
        \label{fig:component-time}
    \end{minipage}
\end{figure*}

\noindent\textbf{Deployment improvement.}
Figs.~\ref{fig:coverage-time}, \ref{fig:coverage-time-ring}, and~\ref{fig:coverage-time-lobby} compare $\mathcal{S}_{\mathrm{plan}}$ over wall time, where a score approaching 1 denotes nearly full coverage with negligible interference. \ours achieves almost full coverage in Doorway and remains near 1 in the multi-AP scenes, with residual interference lowering the score. The right panel of Fig.~\ref{fig:coverage-time} shows radio-twin gradients steering \ours toward higher scores and rapid convergence. AutoMS and AutoBS instead query the twin as a black box without exploiting deployment gradients. Although AutoBS inference is fast after PPO training, each scene requires non-reusable site-specific training to search for its deployment. Thus, its reported wall time includes training from site arrival, not inference alone.

\noindent\textbf{End-to-end deployment efficiency.}
Fig.~\ref{fig:component-time} shows that \ours completes visual twinning, radio twinning, and deployment planning in 5, 3, and 4~min, producing an optimized deployment plan in about 12~min. Although RFDT builds its radio twin in 8~min, it models only specular reflection and diffraction, omitting important diffuse scattering in indoor environments~\cite{franek2011diffuse}. AutoBS and AutoMS perform planning only and require 32 and 76~min. Thus, \ours provides an efficient end-to-end workflow from on-site visual and radio twinning to an optimized deployment.

\subsection{Ablation Studies}
\label{sec:eval-micro}

\noindent\textbf{Joint path planning.}
Table~\ref{tab:path-planning} presents an ablation of the planning targets. The random scheme obtains broad radio and material observations only through inefficient exploration, while the visual-only scheme removes both radio-aware objectives, AP uncertainty and material observability, to efficiently complete geometric exploration. By jointly considering all three objectives, \ours achieves 92\% material observation coverage and a closest AP distance below 1~m while traveling less than 7~m farther than the visual-only scheme.

\begin{figure}[!t]
    \centering
    \begin{minipage}[t]{0.436\columnwidth}
        \vspace{0pt}
        \centering
        \includegraphics[width=\linewidth]{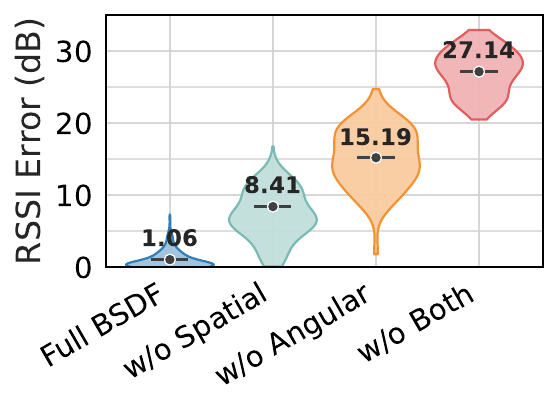}
        \vspace{-19pt}
        \caption{BSDF Ablations.}
        \label{fig:bsdf-ablation}
    \end{minipage}
    \hspace{1.5pt}
    \begin{minipage}[t]{0.436\columnwidth}
        \vspace{0pt}
        \centering
        \includegraphics[width=\linewidth]{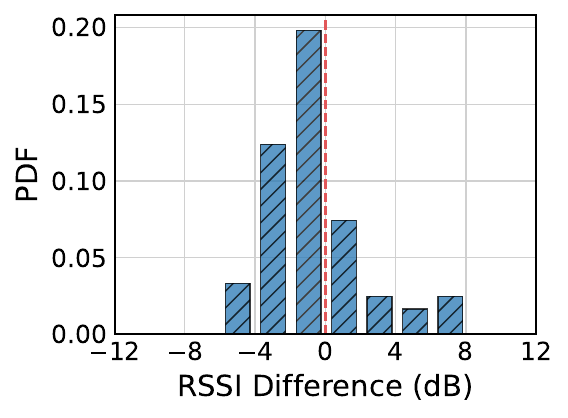}
        \vspace{-20pt}
        \caption{Human Presence Study.}
        \label{fig:human-presence-rssi}
    \end{minipage}
\end{figure}

\noindent\textbf{BSDF-based material modeling.}
Fig.~\ref{fig:bsdf-ablation} ablates spatial variation and angular dependence in the BSDF material model. Removing angular dependence causes greater degradation, while removing both performs worst, confirming their complementarity.
This spatial variation ablation also helps explain RFDT's larger RSSI error in Table~\ref{tab:ring-rssi-error}, since its material mapping relies on externally supplied surface segmentation.

\noindent\textbf{Human presence study.}
Fig.~\ref{fig:human-presence-rssi} reports handheld-minus-unattended RSSI at the same phone position and height. Its slight negative shift indicates modest body attenuation. However, because this shift is small, omitting transient technician presence from radio-twin reconstruction has little impact.

\begin{table}[!t]
    \caption{Ablation of Joint Path Planning.}
    \label{tab:path-planning}
    \centering
    \footnotesize
    \setlength{\tabcolsep}{4.5pt}
    \begin{tabular}{@{}lccc@{}}
        \toprule
        \multirow{2}{*}{\textbf{Planner}}
        & \textbf{Travel}
        & \textbf{Closest AP}
        & \textbf{Material Obs.} \\
        & \textbf{Dist. (m) $^\downarrow$}
        & \textbf{Dist. (m) $^\downarrow$}
        & \textbf{Coverage (\%) $^\uparrow$} \\
        \midrule
        \ours (\emph{Full})       & 231.83 & 0.371 & 92.0 \\
        Visual-only (\emph{w/o Radio}) & 224.96 & 1.445 & 84.6 \\
        Random (\emph{w/o Both})      & 749.13 & 0.161 & 98.7 \\
        \bottomrule
    \end{tabular}
\end{table}

\section{Related Work}
\label{sec:related}

\noindent\textbf{Channel modeling and wireless digital twins.}
Radiance-field and three-dimensional Gaussian splatting (3DGS) models learn site-specific RF fields from sparse measurements but may generalize unreliably to unseen AP placements~\cite{zhao2023nerf2,zhang2026onetwin,wang2026sign,yang2026gsrf,bjorndahl2026beammix,wen2025neural,wen2025wrf,shen2026geometric,wang2026radcloudsplat,nukapotula2025gsparc,wang2026city}.
PropSplat advances this direction by generalizing to held-out Tx locations after training on numerous Tx--Rx coordinates~\cite{bjorndahl2026propsplat}. However, it does not establish reliable relighting from a few existing AP placements, leaving the on-site requirement unmet.
Moreover, ray-tracing pipelines provide physics-grounded predictions and can be enhanced through calibration or learned corrections~\cite{wang20263d,jia2024neural}, but conventional simulators are not fully differentiable with respect to transmitter configurations~\cite{vaara2026differentiable}.
RFDT makes ray tracing differentiable through explicit inverse rendering, enabling unseen-AP prediction and gradient-based optimization~\cite{chen2026physically}.
However, it assumes prebuilt geometry and models only specular reflection and edge diffraction, omitting diffuse scattering that is important in narrow indoor spaces~\cite{franek2011diffuse}.
\ours instead reconstructs metric geometry and collects radio measurements during one guided smartphone walkthrough, then learns a neural BSDF that captures both specular reflection and diffuse scattering.

\noindent\textbf{Dense visual and visual-inertial (VI) SLAM.}
Sparse monocular visual and VI SLAM optimize poses from selected landmarks but yield sparse maps~\cite{campos2021orb,seiskari2022hybvio}. Dense monocular SLAM jointly recovers poses and explicit dense geometry, yet remains scale ambiguous~\cite{murai2025mast3r}. Recent VI SLAM instead uses 3D Gaussian splatting for dense novel view synthesis~\cite{wu2025vings,zhu2026vigs}. Reusing these maps for radio modeling either exposes only relatively sparse Gaussian centers as explicit geometry or adopts existing transmitter-entangled Gaussian RF formulations that cannot relight unseen AP placements~\cite{yang2026gsrf,wen2025wrf}. \ours therefore recovers an explicit dense point cloud, aligns it to metric scale with IMU guidance, and builds a separate relightable radio twin.

\section{Discussion}
\label{sec:discussion}

\noindent\textbf{Human-in-the-loop execution.}
Our software-in-the-loop evaluation omits app-based IMU navigation and human-in-the-loop execution, assuming technicians follow instructions with bounded errors evaluated in \S\ref{sec:eval-slam}. Interface feedback and missed-instruction recovery remain future work.

\noindent\textbf{Edge-assisted visual SLAM.}
Our software-in-the-loop evaluation assumes that phone sensing streams can be delivered to a server for visual SLAM, radio twinning, and planning over a reliable link. AdaptSLAM~\cite{chen2023adaptslam} supports resource-aware edge execution for sparse ORB-SLAM3~\cite{campos2021orb} under constrained communication and computation, while extending this capability to dense visual SLAM remains future work.

\section{Conclusion}
\label{sec:conclusion}

We presented \ours, which converts a guided smartphone walkthrough into a radio-visual twin and an actionable on-site WiFi deployment plan.
\ours combines metric-scale dense visual reconstruction and joint path planning with relightable radio twinning and gradient-based optimization of AP placement, channel, and transmit power.
Across three real-world scenes, software-in-the-loop evaluations demonstrate accurate visual twinning, relightable RSSI prediction, and efficient deployment optimization.
Together, these results show that the complete workflow can support deployment planning within the time budget of an on-site visit.
Future work will integrate app-based human-in-the-loop guidance and communication-aware edge execution for dense visual SLAM.

\balance
\bibliographystyle{IEEEtran}
\bibliography{references}

\end{document}